\documentclass[%
 reprint,
 amsmath,amssymb,
 aps,
]{revtex4-2}
\usepackage{subcaption}

\usepackage{graphicx}
\usepackage{dcolumn}
\usepackage{bm}

\newcommand{\pt}{p_{\rm T}}
\newcommand{\mpt}{\langle \pt \rangle}
\begin{document}

\preprint{APS/123-QED}

\title{Investigating the initial- and final-state effects on higher-order fluctuations of the mean transverse momentum at the LHC}

\author{Chao Zhang}

 \email{chaoz@whut.edu.cn}
 \affiliation{%
School of Physics and Mechanics, Wuhan University of Technology, Wuhan, 430070, China
 }%
\affiliation{Shanghai Research Center for Theoretical Nuclear Physics, NSFC and Fudan University, Shanghai 200438, China}

\author{Siyu Tang}
\email{tsy@wtu.edu.cn}
\affiliation{School of Electronic and Electrical Engineering, Wuhan Textile University, Wuhan 430200, China}
\affiliation{Shanghai Research Center for Theoretical Nuclear Physics, NSFC and Fudan University, Shanghai 200438, China}

\author{Xin-Li Zhao}
\email{zhaoxinli@usst.edu.cn}
\affiliation{College of Science, University of Shanghai for Science and Technology, Shanghai 200093, China}
\affiliation{Key Laboratory of Nuclear Physics and Ion-beam Application (MOE), Institute of Modern Physics, Fudan University, Shanghai 200433, China}
\affiliation{Shanghai Research Center for Theoretical Nuclear Physics, NSFC and Fudan University, Shanghai 200438, China}


\author{Guo-Liang Ma}
\email{glma@fudan.edu.cn}
\affiliation{Key Laboratory of Nuclear Physics and Ion-beam Application (MOE), Institute of Modern Physics, Fudan University, Shanghai 200433, China}
\affiliation{Shanghai Research Center for Theoretical Nuclear Physics, NSFC and Fudan University, Shanghai 200438, China}
%
\author{You Zhou}
\email{you.zhou@cern.ch}
\affiliation{Department of Physics and Astronomy, Aarhus University, DK-8000 Aarhus C, Denmark}

\author{Zi-Wei Lin}%
 \email{Linz@ecu.edu}
\affiliation{%
   Department of Physics, East Carolina University, Greenville, NC 27858, USA 
}%

\date{\today}
\begin{abstract}
Higher-order fluctuations of event-by-event mean transverse momentum ($\pt$) may provide novel constraints on the initial state dynamics of ultra-relativistic nuclear collisions and the subsequent evolution of the produced medium. Following the first experimental measurements of the skewness and kurtosis of mean-$\pt$ fluctuations published recently, we investigate these observables within A Multi-Phase Transport (AMPT) model for pp collisions at $\sqrt{s}=5.02$~TeV, Pb+Pb collisions at $\sqrt{s_{\rm NN}}=5.02$~TeV, and Xe+Xe collisions at $\sqrt{s_{\rm NN}}=5.44$~TeV. The model provides a quantitatively reasonable description of the measured standardized skewness, intensive skewness, and kurtosis over a broad range of system sizes, and reproduces the experimentally observed non-monotonic behavior of the intensive skewness. 
We further investigate the influence of final-state interactions and the local scaling properties of the initial conditions. Our results demonstrate that skewness is particularly sensitive to both effects, especially in semi-central and central collisions, whereas kurtosis exhibits only weak sensitivity. These findings establish higher-order mean-$\pt$ fluctuations, and skewness in particular, as powerful probes of the initial-state structure and collective dynamics in high-energy hadronic and nuclear collisions.

\end{abstract}

\maketitle


\section{\label{sec:level1}Introduction}
Event-by-event fluctuations of mean transverse momentum provide a valuable means to explore the dynamics of the dense matter called the quark-gluon plasma (QGP) created in relativistic heavy-ion collisions~\cite{Shuryak:1997yj,Heiselberg:2000fk}.
The fluctuations in the mean-$\pt$ of final-state particles are affected by the variations in the thermodynamic variables such as temperature~\cite{Stodolsky:1995ds} as well as by non-thermodynamic factors such as the shape and orientation of the colliding nuclei.
Extensive experimental efforts have been devoted to exploring the mean-$\pt$ fluctuations, beginning with the Super Proton Synchrotron (SPS)~\cite{NA49:1999inh,CERES:2003sap,NA49:2003hxt,NA49:2008fag}, followed by the Relativistic Heavy-Ion Collider (RHIC)~\cite{PHENIX:2003ccl,STAR:2005vxr,PHENIX:2002aqz,STAR:2005xhg} and the Large Hadron Collider (LHC)~\cite{ALICE:2014gvd,ALICE:2024apz}.
A non-monotonic dependence of the mean-$\pt$ fluctuations on the centrality or colliding energy has been proposed as a potential signal of the formation of the QGP~\cite{Heiselberg:2000fk}. 
However, the experiments at RHIC~\cite{STAR:2005vxr} and LHC~\cite{ALICE:2014gvd,ALICE:2024apz} have observed neither a clear energy dependence nor a non-monotonic centrality dependence in the mean-$\pt$ variance.

The event-by-event mean-$\pt$ fluctuations, commonly characterized by the variance of the mean-\(p_T\) distribution, have been extensively studied using various theoretical approaches, including transport models and the Color Glass Condensate (CGC) framework.
The string-melting version of the AMPT model~\cite{Lin:2004en,Lin:2021mdn}  has been found to provide 
a reasonable description of the mean-$\pt$ fluctuation data at both RHIC and LHC when 
a relatively large parton scattering cross section and dynamical quark coalescence are used~\cite{Xu:2020pxj}.
Further investigation using the AMPT model has found that baryons exhibit more pronounced mean-$\pt$ fluctuations than mesons, potentially due to the effect of radial flow~\cite{Zhang:2025yyd}.
Containing only hadronic interactions, the UrQMD model~\cite{Bleicher:1999xi,Bass:1998ca} successfully reproduced the mean-$\pt$ fluctuations data at both RHIC~\cite{STAR:2019dow} and LHC~\cite{ALICE:2014gvd}.
Simulations in the color glass condensate framework~\cite{Gelis:2010nm,Weigert:2005us} showed good agreement with data in semi-central and central collisions~\cite{Gavin:2011gr}, where initial spatial fluctuations of the glasma flux tubes couple to a collective flow field.

Measurements of higher-order mean-$\pt$ fluctuations provide an opportunity to investigate the early-stage dynamics of ultra-relativistic nuclear collisions~\cite{Samanta:2023amp,Samanta:2023kfk}. The first experimental measurements of higher-order (skewness and kurtosis) mean-$\pt$ fluctuations were reported by the ALICE Collaboration~\cite{ALICE:2023tej}, opening a new avenue for exploring the properties and dynamical evolution of the strongly interacting matter produced in heavy-ion collisions. In particular, the skewness of mean-$\pt$ fluctuations has been proposed as a distinctive probe of the system's hydrodynamic expansion~\cite{Giacalone:2020lbm}, based on viscous hydrodynamic descriptions that successfully capture the evolution of the QGP in heavy-ion collisions~\cite{Bhadury:2020ivo,Heinz:2011kt,Romatschke:2009im}. The mean-$\pt$ of final-state particles is correlated with the initial energy density of the system~\cite{Gardim:2020sma}, while the skewness of mean-$\pt$ fluctuations is related to the skewness of initial energy-density fluctuations within an effective hydrodynamic framework~\cite{Gardim:2019xjs}. Furthermore, simulations combining initial conditions from the TRENTo model~\cite{Moreland:2014oya} with the V-USPHYDRO viscous hydrodynamic framework~\cite{Noronha-Hostler:2013gga} predict a positively skewed distribution of mean-$\pt$ fluctuations, exceeding the expectations from independent particle emission scenarios~\cite{Giacalone:2020lbm}. Nevertheless, theoretical investigations of higher-order mean-$\pt$ fluctuations remain limited and have primarily relied on hydrodynamic simulations. Further investigations using transport models may therefore provide complementary insights into the underlying collision dynamics. In this work, we employ the AMPT model to investigate higher-order mean-$\pt$ fluctuations in three different collision systems.

The rest of the paper is organized as follows: in section~\ref{sec:level2} we introduce the multiparticle $\pt$ correlator method to study the aforementioned observables. We also discuss the physical changes we made to the AMPT model, which are crucial to this analysis. We then present results from AMPT simulations in three collision systems, compared with experimental data, in section~\ref{sec:level3}. After discussions in section~\ref{sec:level4}, we summarize in section~\ref{sec:level5}.
\section{\label{sec:level2}The methods and the AMPT model}

In this work, we analyze higher-order $\mpt$ fluctuations of charged hadrons using the multiparticle $\pt$ correlator method~\cite{Nielsen:2023znu}. 
Equations~(\ref{eq:simp2}), (\ref{eq:simp3}), and (\ref{eq:simp4}) present the expressions for the two-, three-, and four-particle correlators respectively, where $Q_n$ is expressed as:



\begin{align}
Q_n=\sum_{i=1}^{N_\mathrm{ch}}p_{\text{T},i}^{n}\,.
\label{eq:Qn}
\end{align}
where $p_{\text{T},i}$ denotes the transverse momentum of the $i$th particle and $N_{\mathrm ch}$ is the total number of charged particles in this event.
To eliminate the self-correlation, the correlator formalism imposes constraints on the summation indices.
The use of $Q_n$ in correlator expressions offers significant computational advantages~\cite{Voloshin:2001ei}, particularly for high-multiplicity events where nested-loop calculations become prohibitively expensive. Through Eq.~(\ref{eq:Qn}), $Q_n$ can be computed efficiently using just a single loop.
Note that the two-, three-, and four-particle correlators correspond respectively to the $\mpt$ distribution's variance, skewness, and kurtosis~\cite{Giacalone:2020lbm,ALICE:2023tej}.
\begin{align}
  \langle \Delta p_{\text{T},i}\Delta p_{\text{T},j}\rangle &=  \left<\frac{\sum_{\substack{i, j,\\ i\neq j}}^{N_\mathrm{ch}}(p_{\text{T},i}-\langle\langle p_\text{T}\rangle\rangle)(p_{\text{T},j}-\langle\langle p_\text{T}\rangle\rangle)}{N_\mathrm{ch}(N_\mathrm{ch}-1)}\right> \notag \\
 &= \left<\frac{Q_1^2-Q_2}{N_\mathrm{ch}(N_\mathrm{ch}-1)}\right>-\left<\frac{Q_1}{N_\mathrm{ch}}\right>^{2}\,,
  \label{eq:simp2}
\end{align}

\begin{align}
  &\langle \Delta p_{\text{T},i}\Delta p_{\text{T},j}\Delta p_{\text{T},k}\rangle \notag \\ &= \left<\frac{\sum_{\substack{i, j, k,\\ i\neq j\neq k}}^{N_\mathrm{ch}}(p_{\text{T},i}-\langle\langle p_\text{T}\rangle\rangle)(p_{\text{T},j}-\langle\langle p_\text{T}\rangle\rangle)(p_{\text{T},k}-\langle\langle p_\text{T}\rangle\rangle)}{N_\mathrm{ch}(N_\mathrm{ch}-1)(N_\mathrm{ch}-2)}\right>\nonumber \notag \\ &=\left<\frac{Q_1^3-3Q_2Q_1+2Q_3}{N_\mathrm{ch}(N_\mathrm{ch}-1)(N_\mathrm{ch}-2)}\right>-3\left<\frac{Q_1^2-Q_2}{N_\mathrm{ch}(N_\mathrm{ch}-1)}\right>\left<\frac{Q_1}{N_\mathrm{ch}}\right> \notag \\&+2\left<\frac{Q_1}{N_\mathrm{ch}}\right>^3\,,
  \label{eq:simp3}
\end{align} 

\begin{widetext}
\begin{align}
 & \langle\Delta p_{\text{T},i}\Delta p_{\text{T},j}\Delta p_{\text{T},k}\Delta p_{\text{T},l}\rangle = \left<\frac{\sum_{\substack{i, j, k, l,\\ i\neq j\neq k\neq l}}^{N_\mathrm{ch}}(p_{\text{T},i}-\langle\langle p_\text{T}\rangle\rangle)(p_{\text{T},j}-\langle\langle p_\text{T}\rangle\rangle)(p_{\text{T},k}-\langle\langle p_\text{T}\rangle\rangle)(p_{\text{T},l}-\langle\langle p_\text{T}\rangle\rangle)}{N_\mathrm{ch}(N_\mathrm{ch}-1)(N_\mathrm{ch}-2)(N_\mathrm{ch}-3)}\right> \nonumber\\
  &=\left<\frac{Q_1^4-6Q_4+8Q_1Q_3-6Q_1^2Q_2+3Q_2^2}{N_\mathrm{ch}(N_\mathrm{ch}-1)(N_\mathrm{ch}-2)(N_\mathrm{ch}-3)}\right>\nonumber
  -4\left<\frac{Q_1^3-3Q_2Q_1+2Q_3}{N_\mathrm{ch}(N_\mathrm{ch}-1)(N_\mathrm{ch}-2)}\right>\left<\frac{Q_1}{N_\mathrm{ch}}\right>\nonumber\\
  &+6\left<\frac{Q_1^2-Q_2}{N_\mathrm{ch}(N_\mathrm{ch}-1)}\right>\left<\frac{Q_1}{N_\mathrm{ch}}\right>^2-3\left<\frac{Q_1}{N_\mathrm{ch}}\right>^4\,.
  \label{eq:simp4}
\end{align}
\end{widetext}
where angular brackets $\left<...\right>$ represent an event average over all events, and the doubly-averaged transverse momentum $\left<\left<\pt\right>\right>= \left<Q_1/N_\mathrm{ch}\right>$ is computed by first evaluating the event-wise mean transverse momentum and subsequently averaging over the event ensemble.
Two distinct measures that quantify the skewness of the $\mpt$ distribution,  the standardized skewness $\gamma_{\mpt}$ and the intensive skewness $\Gamma_{\mpt}$, are constructed from two- and three-particle $\pt$ correlators as follows:

\begin{equation}
\gamma_{\langle p_\mathrm{T}\rangle}=\frac{\langle \Delta p_{\text{T},i}\Delta p_{\text{T},j}\Delta p_{\text{T},k}\rangle}{\langle \Delta p_{\text{T},i}\Delta p_{\text{T},j}\rangle^{3/2}}\,,
  \label{eq:standardized_skewness}
\end{equation}
and
\begin{equation}
\Gamma_{\langle p_\mathrm{T}\rangle}=\frac{\langle \Delta p_{\text{T},i}\Delta p_{\text{T},j}\Delta p_{\text{T},k}\rangle\langle\langle p_\text{T}\rangle\rangle}{\langle \Delta p_{\text{T},i}\Delta p_{\text{T},j}\rangle^{2}}\,.
  \label{eq:intensive_skewness}
\end{equation}
The kurtosis $\kappa_{\mpt}$ is defined with two- and four-particle correlators:
\begin{equation}
  \kappa_{\langle p_\mathrm{T}\rangle}=\frac{\langle\Delta p_{\text{T},i}\Delta p_{\text{T},j}\Delta p_{\text{T},k}\Delta p_{\text{T},l}\rangle}{\langle\Delta p_{\text{T},i}\Delta p_{\text{T},j}\rangle^{2}}\quad.
  \label{eq:dynamic_kurtosis}
\end{equation}

We used the string-melting version of a multi-phase transport (AMPT) model to investigate the skewness and kurtosis of mean transverse-momentum fluctuations.  The AMPT model is a microscopic transport model that describes the system's phase space evolution in heavy-ion collisions~\cite{Lin:2004en,Lin:2021mdn}. The model has four main parts: the HIJING event generator~\cite{Wang:1991hta} for initial conditions, the parton cascade ZPC~\cite{Zhang:1997ej}, hadronization via a spatial quark coalescence model~\cite{Lin:2001zk}, and hadronic interactions described by an extended ART model~\cite{Li:1995pra}. The string-melting version of the AMPT model applies when the QGP is expected to form and has been shown to describe bulk matter well, including particle yields, $\pt$ spectra, and anisotropic flows~\cite{Lin:2014tya,He:2017tla,Ma:2016fve,Tang:2024kot} in heavy-ion collisions. In recent years, many efforts have been made to improve the model, including improvements to quark coalescence~\cite{He:2017tla}, the implementation of modern parton distribution functions and nuclear shadowing functions~\cite{Zhang:2019utb}, local scaling of the key parameters in the initial condition~\cite{Zhang:2021vvp}, and improvements to heavy-flavor production~\cite {Zheng:2019alz,Zhang:2022fum,Zhang:2024zga}. In this work, the AMPT model with the aforementioned improvements is utilized to study the higher-order mean-$\pt$ fluctuations in three different collision systems.
We follow the same procedure as in the experimental analysis to calculate the observables; i.e., we calculate the mean-$\pt$ correlators in a unit-multiplicity bin for a given centrality class, then combine them using the centrality-bin-width correction method~\cite{Luo:2013bmi}. 

The public AMPT model can reproduce several observables at RHIC and LHC, such as yields, $\pt$ spectra, and anisotropic flow of bulk particles. However, it fails to describe the $\langle \pt \rangle$ of charged particles across different centralities within a given system or across different collision systems. In our recent work~\cite{Zhang:2021vvp}, we addressed this limitation by introducing a local nuclear scaling of the parameter $b_L$ as used in the Lund symmetric string fragmentation function~\cite{Andersson:1983jt,Andersson:1983ia}: 

\begin{align}
f(z) \propto z^{-1}(1-z)^{a_L}~e^{-b_L m^2_{\rm T}/z}, 
\end{align} 
where $z$ is the produced hadron's light-cone momentum relative to the original string, and $m_T$ is the transverse mass of the hadron. 
It is known that in the AMPT model, the averaged transverse momentum of massless hadrons from fragmentation is related to the Lund string fragmentation parameters $a_L$ and $b_L$~\cite{Lin:2004en}:
\begin{align}
\label{eq:pt2}
\langle p_{\rm T}^{2}\rangle=\frac{1}{b_L(2+a_L)}.
\end{align}

Therefore, the average transverse momentum of partons from the string-melting mechanism, and consequently the spectrum of final-state charged particles, depend strongly on the Lund parameter $b_L$. The AMPT model is improved by connecting the $b_L$ parameter with the nuclear thickness function $T_A$:

\begin{eqnarray}
\label{eq:bl}
b_L(s_A,s_B,s)=\frac {b_L^{pp}} {\left [ \sqrt {T_A(s_A) T_B(s_B)}/T_p \right ]^{\beta(s)}},
\end{eqnarray}

where $b_L^{pp}$=0.7 $\rm GeV^{-2}$  is determined from the experimental data of $\langle \pt \rangle$ in pp collisions over the energy range from 20 $\rm GeV$ to 13 $\rm TeV$. The nuclear thickness function $T_A(s_A)$ is calculated from the Woods-Saxon nuclear density profile at the transverse distance $\rm s_A$ from the center of the nucleus A. We take $T_p = 0.22 \rm~fm^{-2}$ as the nuclear thickness function for a proton. The $\beta(s)$ is parametrized as a function of the collision energy $\sqrt{s}$(GeV per nucleon pair) using a unit step function.
\begin{eqnarray}
\beta(s)=0.620+ 0.112\ln \left (\frac{\sqrt{s}}{200} \right ) \Theta (\sqrt{s}-200).
\end{eqnarray}

In this prescription, the $b_L$ parameter is expected to be smaller for larger systems, which will lead to higher mean transverse momentum of initial partons, similar to the effect of a higher initial temperature in hydrodynamic models. Therefore, for the first time, the string melting AMPT can describe~\cite{Zhang:2021vvp} the $\langle \pt \rangle$ of charged particles as a function of centrality in a given system or across different collision systems. As a result, it can provide more reliable descriptions of observables such as the mean-$\pt$ fluctuations in relativistic heavy-ion collisions. 
\begin{figure}[!htb]
 \begin{center}
\includegraphics[scale=0.40]{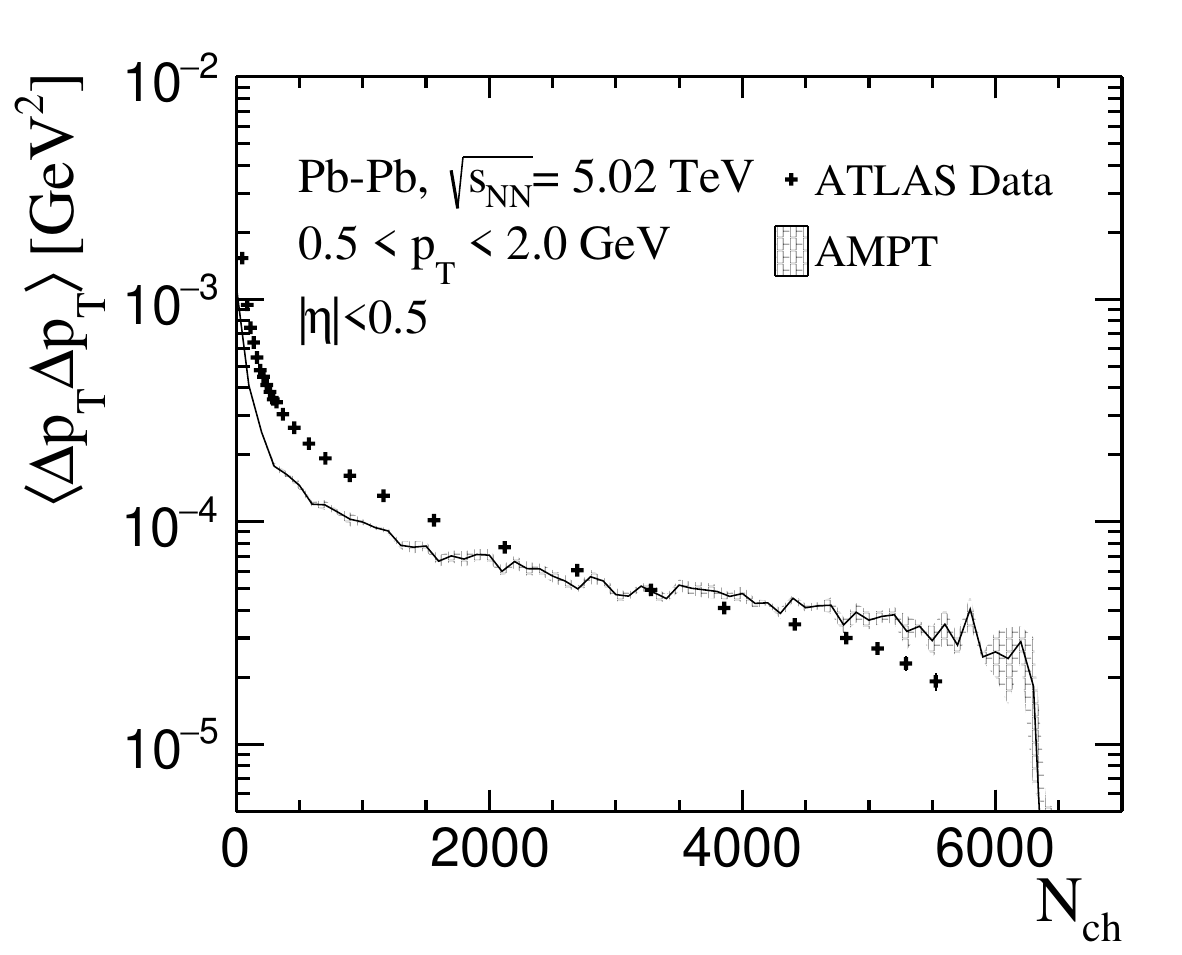}
\caption{The mean-$\pt$ variance as a function of charged hadron multiplicity in Pb+Pb collisions at 5.02 TeV from the AMPT model compared with the ATLAS data~\cite{ATLAS:2019pvn}.
\label{Fig1}
}
\end{center}
\end{figure}

\section{\label{sec:level3}Results}

Figure~\ref{Fig1} shows the variance of the charged hadron mean-$\pt$ as a function of the multiplicity in Pb+Pb collisions at 5.02 TeV from the AMPT model simulations in comparison with the experimental data~\cite{ATLAS:2019pvn}. Note that the multiplicity is determined from charged hadrons within $0.5 < \pt < 5$ GeV/c and $|\eta|<2.5$. The symbols represent the experimental data from the ATLAS collaboration, while the lines represent the results from the AMPT model. The AMPT model reasonably describes fluctuations in semi-central collisions, though it tends to underestimate them in peripheral collisions and overestimate them in central collisions. However, the model captures the general trend of the experimental data. 
\begin{figure}[!htb]
 \begin{center}
\includegraphics[scale=0.55]{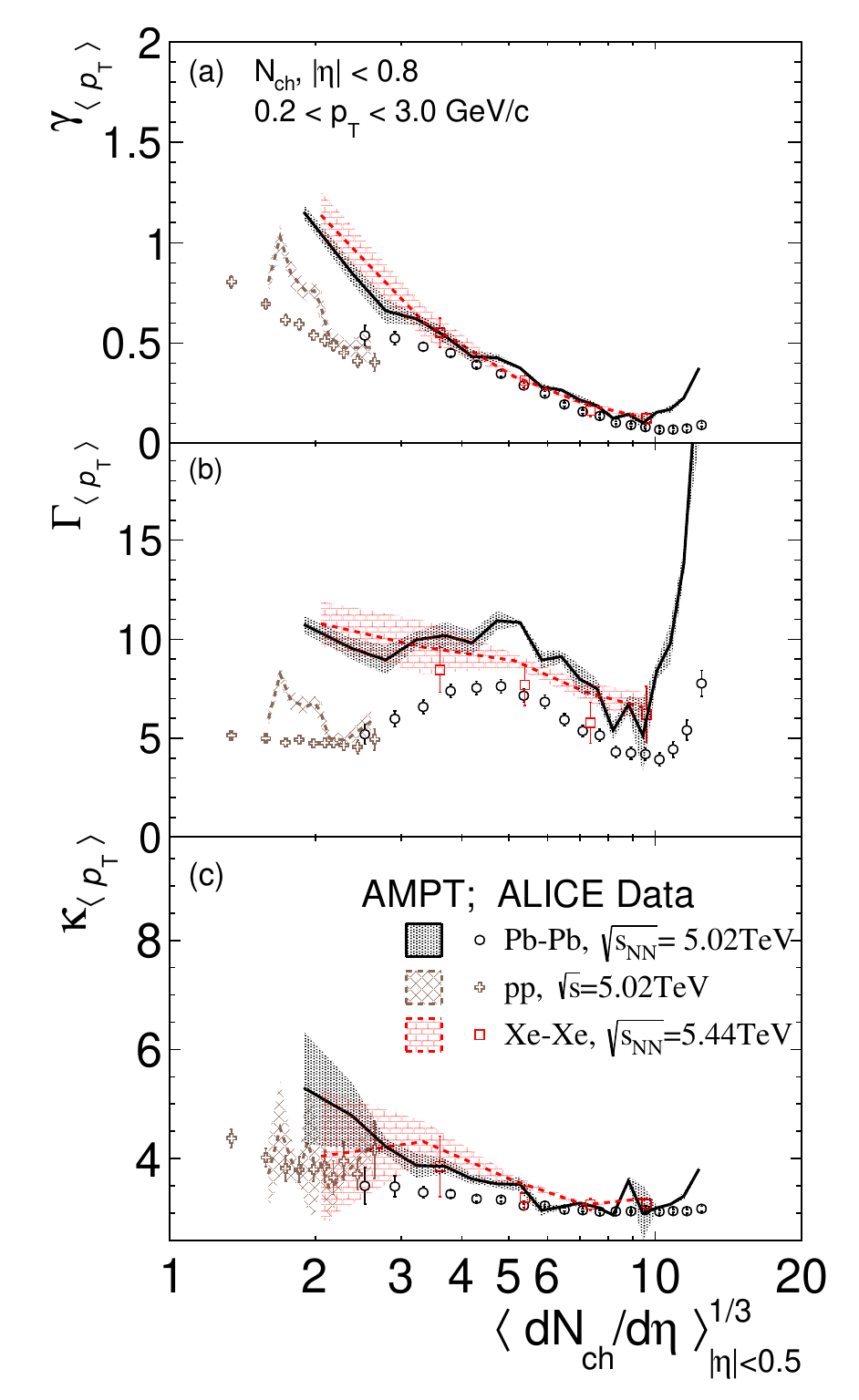}
\caption{(a) Standardized skewness $\gamma_{\langle \pt\rangle}$, (b) intensive skewness $\Gamma_{\langle \pt\rangle}$ and (c) kurtosis $\kappa_{\langle \pt \rangle}$ as a function of $\langle d\mathrm{N_{ch}}/d\eta \rangle^{1/3}_{|\eta|<0.5}$ in Pb+Pb collisions at 5.02 TeV, Xe+Xe collisions at 5.44 TeV and pp collisions at 5.02 TeV from the AMPT model calculations in comparison with the experimental data~\cite{ALICE:2023tej}.
\label{Fig2}
}
\end{center}
\end{figure}

We next investigate the standardized skewness $\gamma_{\langle\pt\rangle}$, intensive skewness $\Gamma_{\langle\pt\rangle}$ and kurtosis $\kappa_{\langle\pt\rangle}$ of mean-$\pt$ fluctuations as functions of  the cube root of average charged particle multiplicity at mid-rapidity $\langle d\mathrm{N_{ch}}/d\eta \rangle^{1/3}_{|\eta|<0.5}$ across three collision systems: Pb+Pb collisions at 5.02 TeV, Xe+Xe collisions at 5.44 TeV and pp collisions at 5.02 TeV. The centrality(multiplicity) class is determined from the charged hadron multiplicity within $-3.7<\eta<-1.7$ and $2.8<\eta<5.1$, the $\langle dN_{ch}/d\eta \rangle^{1/3}_{|\eta|<0.5}$ is then calculated for each centrality class.
Fig.~\ref{Fig2} shows the AMPT results alongside the experimental data for comparison.

For pp collisions, the AMPT model overestimates both the standardized skewness and the intensive skewness in the low multiplicity region, while it describes the data reasonably well at higher multiplicities. As a result, the AMPT model shows a steeper decrease with increasing multiplicity than the experimental data. In contrast, the AMPT model reasonably describes the kurtosis across the full multiplicity range. For Pb+Pb collisions, the AMPT model captures the trends of all three observables, including the non-monotonic behavior of the intensive skewness observed in the high-multiplicity region. Although it overestimates the standardized skewness and the intensive skewness in the low-multiplicity region, the overall agreement with the data remains good. Finally, for the Xe+Xe collisions, the AMPT model reproduces both the magnitude and the decreasing trends of the experimental data for all three observables. 

\begin{figure}[htbp]
\includegraphics[scale=0.45]{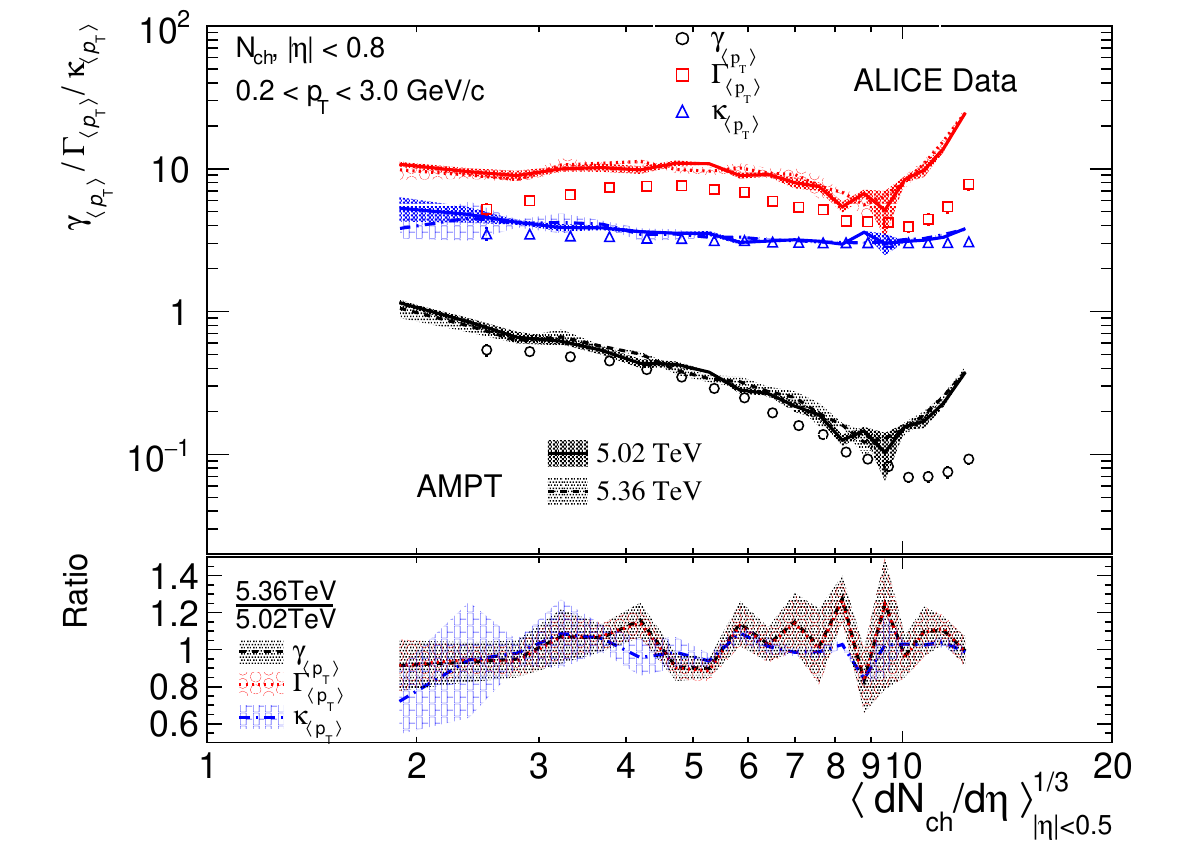}
\caption{The standardized skewness, intensive skewness and kurtosis as a function of $\langle dN_{ch}/d\eta \rangle^{1/3}_{|\eta|<0.5}$ in Pb+Pb collisions at 5.02 TeV and 5.36 TeV from the AMPT model in comparison with the data at 5.02 TeV.
\label{Fig3}
}
\end{figure}
\begin{figure}[!htb]
 \begin{center}
\includegraphics[scale=0.45]{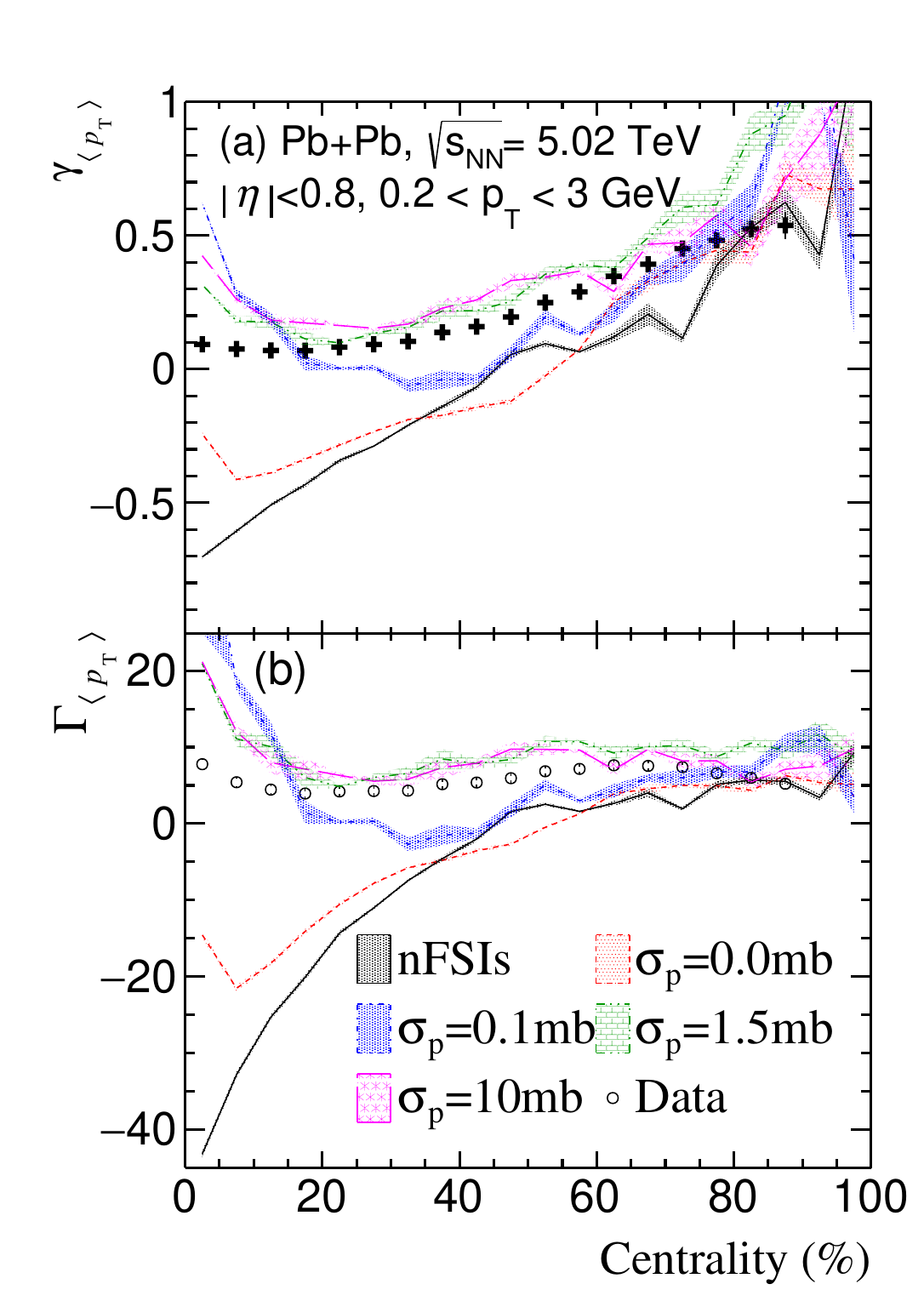}
\caption{(a) Standardized skewness $\gamma_{\langle \pt\rangle}$ and (b) intensive skewness $\Gamma_{\langle \pt\rangle}$ as a function of centrality in Pb+Pb collisions at 5.02 TeV from the AMPT model with different configurations in comparison with the experimental data.
\label{Fig4}
}
\end{center}
\end{figure} 

The LHC has just completed data taking for Pb+Pb collisions at 5.36 TeV in the Run 3 program, the highest energy ever achieved for Pb ions. Accordingly, Fig.~\ref{Fig3} shows predictions for the standardized skewness, intensive skewness, and kurtosis at this energy. The results are compared to the AMPT model simulations and experimental data at 5.02 TeV. The bottom panel shows the ratio of the results from 5.36 TeV to those at 5.02 TeV. We find that the AMPT model predictions at 5.36 TeV are nearly the same as those at 5.02 TeV, likely because of the small difference in collision energy.

\section{\label{sec:level4}Discussions}

We investigate the effects of final-state interactions and the local scaling effects in the initial state on the three observables in this section.
Fig.~\ref{Fig4}(a) and (b) show the standardized skewness $\gamma_{\langle \pt\rangle}$ and the intensive skewness $\Gamma_{\langle \pt\rangle}$, respectively, as a function of the centrality from the AMPT model with different parton cross sections $\sigma_{p}$ in comparison with the data. For reference, results obtained without final-state interactions, i.e., with both partonic and hadronic rescatterings turned off, are also shown (labeled as ``nFSIs''). From the figure, we observe that the effects of final-state interactions on both observables behave similarly.  When the final-state interactions are turned off, $\gamma_{\langle \pt\rangle}$ and $\Gamma_{\langle \pt\rangle}$ show a decreasing trend with decreasing centrality (i.e., from peripheral to central collisions) across the entire range, reaching negative values from semi-central to central collisions. The effects of hadronic scatterings on these observables are relatively modest. In the most central collisions, although the values remain negative, hadronic interactions partially reverse the decreasing trend. 

In contrast, the partonic interactions have a stronger impact. Even with small parton cross sections, $\gamma_{\langle \pt \rangle}$ and $\Gamma_{\langle \pt \rangle}$ become positive for central collisions. As the parton cross section increases from 0 to 1.5mb, both observables increase accordingly. These results suggest that the observed non-monotonic behavior of the intensive skewness is driven by final-state interactions in the AMPT model.

To better understand the physical origin of the skewness behavior, we compare the AMPT results with expectations from a thermal single-particle transverse momentum distribution. 
%
A Boltzmann distribution in momentum gives a positive single-particle skewness $S_{\rm single}$ (on the order of 1).
For independent particle emission, the skewness of the event-averaged transverse momentum follows the relation:
\begin{equation}
S_M=\frac{S_{\rm single}}{\sqrt{N}},
\end{equation}
where $N$ denotes the particle multiplicity. Therefore, a Boltzmann-like thermal distribution naturally gives a positive skewness due to its asymmetric high-$\pt$ tail.

In the AMPT calculations, we find that including parton scattering drives the skewness toward positive values, indicating that partonic interactions play an important role in establishing a more thermalized momentum distribution. This behavior is consistent with the thermal expectation above, suggesting that the increase in skewness induced by parton scattering results from enhanced thermalization in the partonic phase.

\begin{figure}[htbp]
\includegraphics[scale=0.45]{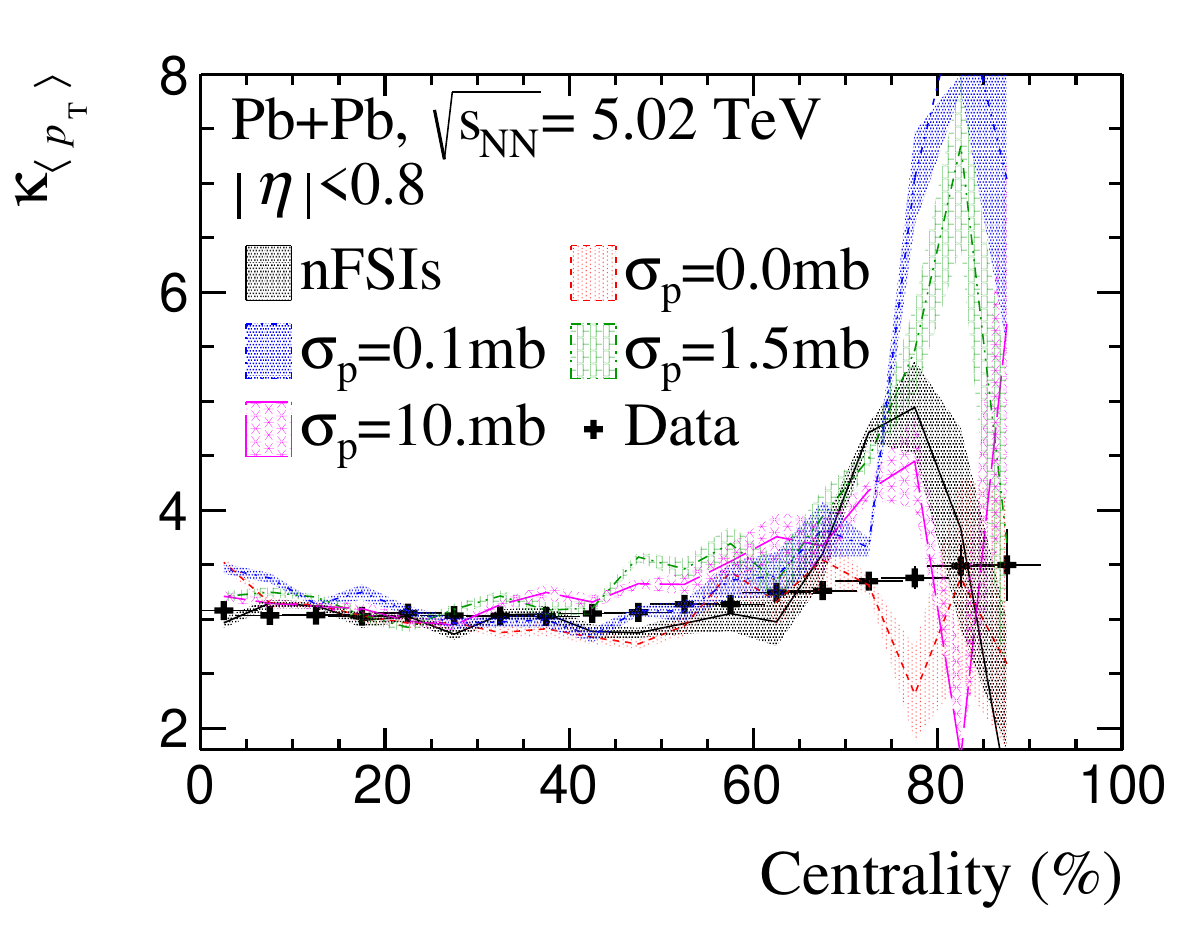}
\caption{Same as Fig~\ref{Fig4} but for the kurtosis.
\label{Fig5}
}
\end{figure}

Fig.~\ref{Fig5} shows the kurtosis of the charged-particle mean transverse momentum as a function of centrality from the AMPT model, with and without final-state interactions, at 5.02 TeV, compared with the experimental data.
Unlike skewness, kurtosis is largely insensitive to final-state interactions except in peripheral collisions.
\begin{figure}[htbp]
\includegraphics[scale=0.45]{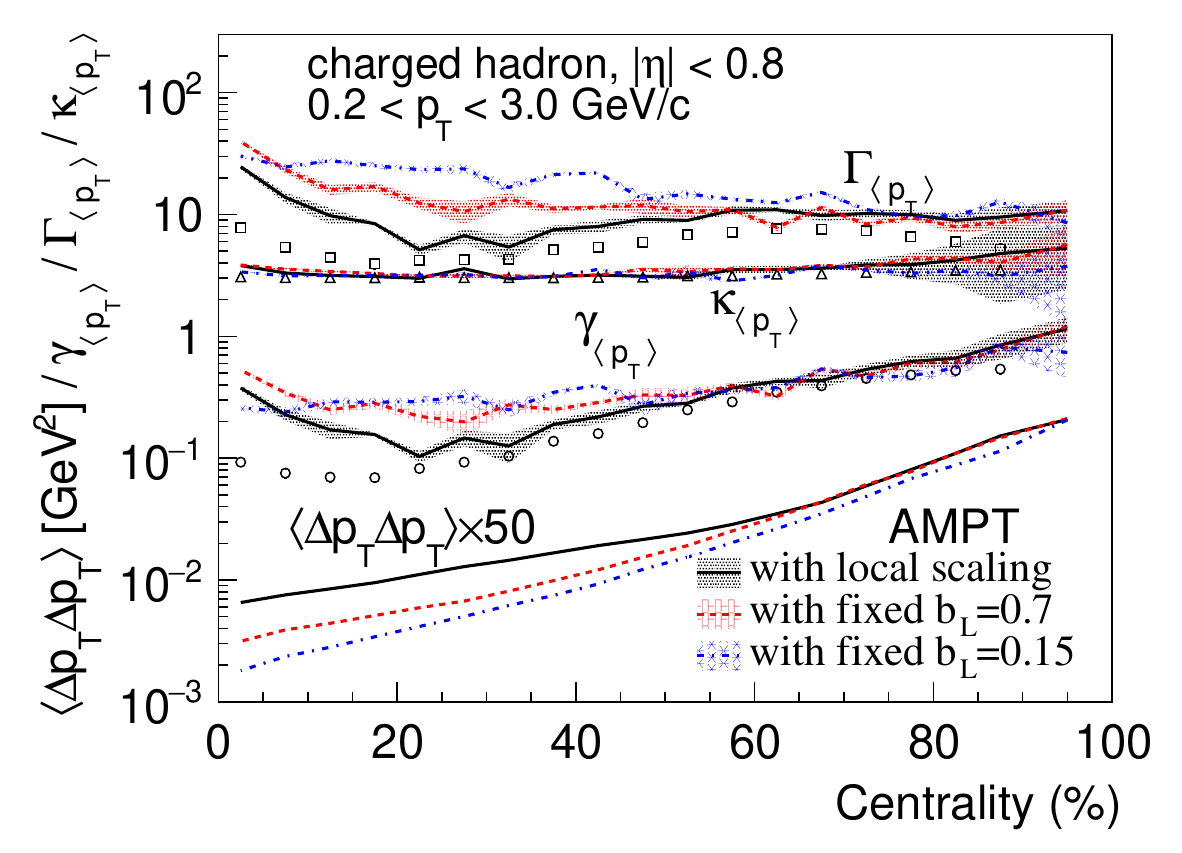}
\caption{The variance, standardized skewness, intensive skewness, and kurtosis as a function of centrality in Pb+Pb collisions at 5.02 TeV from the AMPT model, with local scaling and with fixed lund parameter $b_L$= 0.15 or 0.7 $\rm{GeV^{-2}}$, compared with the data.
\label{Fig6}
}
\end{figure}

Figure~\ref{Fig6} shows the variance, standardized skewness, intensive skewness and kurtosis as functions of centrality in Pb+Pb collisions at 5.02 TeV, with and without local scaling in the initial state. When local scaling is turned off, we take the Lund parameter $b_{L}$ as a constant value of 0.7 or 0.15 $\mathrm{GeV}^{-2}$. The variance, standardized skewness, and intensive skewness are found to be sensitive to local scaling, particularly in semi-central and central collisions. 
With local scaling turned off (e.g, $b_L=0.7 \mathrm{GeV}^{-2} $), the variance is suppressed, which partially accounts for the enhancement of both skewness values and their further deviation from the experimental data.
A smaller value of $b_L=0.15  \mathrm{GeV}^{-2} $ further suppresses the variance, which in turn raises the skewness.
In contrast, kurtosis is insensitive to local scaling.
The observed insensitivity of the kurtosis to both the initial-state local-scaling effect and final-state interactions is particularly interesting. This suggests that the kurtosis of the event-by-event mean transverse momentum distributions may be less affected by certain aspects of the collision system's dynamical evolution, potentially allowing it to retain information about initial-state properties. This raises the possibility of using the kurtosis as a complementary observable to investigate initial-state nuclear effects, such as nuclear deformation and spatial density distributions. In particular, it would be interesting to further explore its sensitivity to nuclear structure by incorporating realistic nuclear configurations into the AMPT model. Such studies could provide additional insights into the extent to which higher-order fluctuations of mean transverse momentum distributions reflect the initial-state properties of colliding nuclei.

\section{\label{sec:level5}Summary}
In summary, we have studied the higher-order mean-$\pt$ fluctuations in Pb+Pb and pp collisions at 5.02 TeV and Xe+Xe collisions at 5.44 TeV using a multiphase transport model. The AMPT model provides a reasonable description of the standardized skewness, intensive skewness, and kurtosis in all three collision systems. In addition, we predict observables in Pb+Pb collisions at 5.36 TeV, with results similar to those at 5.02 TeV. We further investigate both final-state effects and local initial-state scaling effects on the three observables. We find that the standardized skewness and intensive skewness are sensitive to both effects in semi-central and central collisions, while the kurtosis is found to be largely insensitive. In addition, results from the AMPT model show that the observed non-monotonic behavior of the intensive skewness is due to final-state interactions. This work lays the foundation for a deeper understanding of the dynamical fluctuations of the evolution of dense matter in relativistic heavy-ion collisions.

\begin{acknowledgments}
This work is supported in part by the National Natural Science Foundation of China under Grant Nos. 12405159(C.Z.),  12405158(S.T.), 12105054 (X.Z.), the Natural Science Foundation of Hubei Province under Grant No. 2024AFB136
and by the Key Laboratory of Quark and Lepton Physics (MOE) in Central China Normal University under Grant No. QLPL2023P01(C. Z.), the ERC grant (InitialConditions, 101077147), and Independent Research Fund Denmark 2064-00052B (Y.Z.), the National Natural Science Foundation of China under Grants Nos.12325507, 12147101, 11961131011, 11890710, 11890714, 11835002, the Strategic Priority Research Program of Chinese Academy of Sciences under Grant No. XDB34030000, and the Guangdong Major Project of Basic and Applied Basic Research under Grant No. 2020B0301030008 (G.M.), the National Science Foundation under Grant No. 2310021 (Z.W.L.).

\end{acknowledgments}

\bibliography{apssamp}
\end{document}